\documentclass[twocolumn,amsmath]{aastex702}
\usepackage{booktabs}

\begin{document}

\title{Absorption features of XDINS J2143+0654: a key to understanding the nature of compact stars}
\shorttitle{Absorption features of XDINS J2143}
\shortauthors{Wang et al.}
\correspondingauthor{Renxin Xu}

\author{Yiding Wang}
\affiliation{Department of Astronomy, School of Physics, Peking University,
Beijing 100871, People's Republic of China}
\email{yd_wang@stu.pku.edu.cn}

\author{Zhaosheng Li}
\affiliation{School of Science, Qingdao University of Technology,
Qingdao 266525, People's Republic of China}
\email{lizhaosheng@qut.edu.cn}

\author{Junjie Mao}
\affiliation{Department of Astronomy, Tsinghua University,
Beijing 100084, People's Republic of China}
\email{jmao@tsinghua.edu.cn}

\author{Adriana Mancini Pires}
\altaffiliation{Co-corresponding author}
\affiliation{Center for Lunar and Planetary Sciences, Institute of Geochemistry, Chinese Academy of Sciences, Guiyang 550081, People's Republic of China}
\affiliation{Leibniz Institute for Astrophysics Potsdam (AIP), An der Sternwarte 16, 14482 Potsdam, Germany}
\email[show]{adriana@mail.gyig.ac.cn}

\author{Renxin Xu}
\affiliation{Department of Astronomy, School of Physics, Peking University,
Beijing 100871, People's Republic of China}
\email[show]{r.x.xu@pku.edu.cn}

\begin{abstract}
Recently, Hubble Space Telescope (HST) observations of RX~J2143.0+0654 (J2143), a member of the Magnificent Seven (M7), 
revealed that while its ultraviolet emission is consistent with the Rayleigh--Jeans tail of a thermal spectrum, a distinct power-law component with $f_\nu\propto\nu^{\alpha_{\mathrm{opt}}}$ ($\alpha_{\mathrm{opt}}\simeq-0.8$) dominates its optical and infrared emission.
To explain the power-law component of J2143, we construct a model to interpret it as synchrotron emission from electrons supplied by a remnant disk and accelerated near the magnetospheric boundary.
This model requires a magnetic dipole field weaker than that inferred from pure magnetic-dipole braking.
To obtain an independent field estimate, we interpret the candidate X-ray absorption features in an electron sea oscillation model, yielding a surface field $B_{\mathrm{s}}\sim 1.9\times10^{12}\rm~G$, consistent with our low-field scenario.
These absorption features could be detected with future advanced facilities (e.g., SQUDE and HUBS).
\end{abstract}

\section{Introduction}           %
\label{sect:intro}
The Magnificent Seven (M7), a group of nearby X-ray dim isolated neutron stars (XDINSs) discovered by ROSAT \citep{Trumper1982ROSAT} in the 1990s \citep{Zampieri2001J2143}, are a unique laboratory for investigating the nature of supra-nuclear matter, both at the surface and in the interior of compact objects. Their most remarkable observational property is that their X-ray spectra are dominated by pure thermal emission without a significant non-thermal power-law component, well approximated by a blackbody with $kT \sim 0.1\,\mathrm{keV}$ \citep{Pavlov2026J2143}. Precise timing measurements \citep{BogdanovHo2024Timing} show that they are slowly rotating compact stars with spin periods $P \sim 1\text{--}10\,\mathrm{s}$. Although the M7 were discovered in X-rays, their intrinsic X-ray luminosities are modest ($L_{\rm X} \sim 10^{30}\text{--}10^{32}\rm~erg\,s^{-1}$), and their detection is largely enabled by their proximity to Earth. Another well-established characteristic of the M7 is their faintness in the optical band (typically $L_{\rm opt} < 10^{-3} L_{\rm X}$) and the lack of confirmed detections in other wavebands, particularly in the radio \citep{Kondratiev2008RadioSearch}. 

However, the broadband spectra of the M7 are not fully described by a single blackbody. Despite their optical faintness, they consistently exhibit an ultraviolet-optical (UV-O) excess above the low-energy extrapolation of the X-ray blackbody. 
Moreover, 
some members of the M7 exhibit UV-O spectra significantly flatter
than the canonical Rayleigh--Jeans (RJ) tail ($f_{\nu} \propto \nu^{2}$) \citep{Kaplan2011OpticalUV}. 
A common explanation for this UV-O excess is a two-blackbody surface model, in which a cooler component with a larger emitting area accounts for the excess \citep{Schwope2009J2143}, but \citet{WangWY_2017} proposed bremsstrahlung emission from a strangeon (a nucleon-like multiquark bound state) star atmosphere as an alternative.
Another explanation for the optical excess is thermal emission from the magnetically heated inner rim of a fallback disk in the propeller regime \citep{ref_PAV014}.

Recently, with HST \citep{Dalcanton2009HST} observations, \citet{Pavlov2026J2143} discovered that while the UV flux remains consistent with an RJ tail, the optical and infrared emission of XDINS J2143+0654 (hereafter J2143), a member of the M7, is instead dominated by a separate power-law component. 
Several interpretations have been discussed, including an unusual pulsar wind nebula (PWN) or a multi-temperature disk \citep{Pavlov2026J2143}. A PWN interpretation is closely tied to the poorly understood pulsar death-line problem \citep{ChenRuderman1993DeathValley}, which is especially acute for the M7 given their high inferred dipole fields yet persistent lack of ordinary radio pulsations \citep{Kondratiev2008RadioSearch}. 
The multi-temperature disk interpretation also faces a dynamical challenge as we discuss in Section~\ref{subsect:power-law}.
These tensions between observations and existing models motivate us to explore an alternative mechanism.

In this work, we propose a remnant debris disk scenario to explain this unusual power-law component. In our model, a remnant disk acts as a mass reservoir feeding a self-similar inflow \citep{NarayanYi1994} that transports material to the magnetospheric boundary. Because the system operates in the propeller regime, most of the inflowing material is expelled at the boundary, while a small fraction supplies the relativistic electrons that produce the power-law continuum via synchrotron radiation. Crucially, the expelled matter also carries away stellar angular momentum, so the observed spin-down is driven primarily by propeller-induced mass ejection rather than pure magnetic dipole radiation. As a result, our scenario requires J2143 to possess a weaker dipole magnetic field than conventionally inferred from magnetic dipole braking.

Therefore, a key to understanding the nature of J2143 is relevant to the magnetic field, and the X-ray absorption spectrum offers an independent test of this low-field picture. In particular, the reported absorption features, including a candidate feature near $0.55\rm~keV$ \citep{ManciniPires2023eROSITA}, resemble the hydrocyclotron oscillation modes of a surface electron sea expected by \citet{Xu2012Hydrocyclotron}. The surface magnetic field implied by this interpretation is compatible with our weak-dipole propeller model. We thus apply the electron sea framework to estimate the best-fitting surface magnetic field, which in turn provides an upper limit on the dipole field. Given that the $0.55\rm~keV$ feature remains tentative, we further assess the capabilities of current and future X-ray instruments to confirm its presence and constrain its spectral properties, thereby providing observational tests of the electron sea interpretation.

The remainder of this paper is organized as follows. We review the basic properties of J2143 in Section~\ref{subsect:basic} and present our synchrotron model for the power-law component in Section~\ref{subsect:power-law}. 
In Section~\ref{subsect:elec sea}, we estimate the surface magnetic field with the electron sea oscillation theory. 
The prospects for detecting and characterizing the candidate 0.55~keV absorption feature are investigated in Section~\ref{subsect:abs_check}.
Finally, we summarize our conclusions in Section~\ref{sect:con}.

\section{The nature of J2143}

\subsection{The Basics}\label{subsect:basic}
J2143 has a long spin period, estimated as $P\sim9.4\rm~{s}$ \citep{Zane2005J2143}. Using X-ray timing observations spanning approximately two decades, \citet{BogdanovHo2024Timing} obtained a precise spin-down measurement of $P=9.428\rm~s$ and $\dot{P}=(4.145^{+0.005}_{-0.004})\times10^{-14}\rm~s\,s^{-1}$. These timing parameters imply a rotational energy-loss rate of $\dot{E}_{\rm rot}=4\pi^2I\dot{P}/P^3\simeq1.95\times10^{30}I_{45}\rm~{erg\,s^{-1}}$, where $I_{45}=I/(10^{45}\rm~{g\,cm^2})$ is the normalized moment of inertia.
Assuming an orthogonal magnetic dipole rotating in vacuum and adopting canonical values of $R=10^6\rm~{cm}$ and $I=10^{45}\rm~{g\,cm^2}$ gives an equatorial surface dipole field of $B_{\rm sd}\simeq2.0\times10^{13}\rm~{G}$. 

The radio properties of J2143 remain uncertain. A search with the Green Bank Telescope yielded no detection of radio emission at $820\,\mathrm{MHz}$ \citep{ref_PAV038}. 
More recently, \citet{RodinFedorova2026J2143Radio} reported six candidate detections of pulsed radio emission from J2143 in approximately 350 hours of observations at 111 MHz with the Big Scanning Array radio telescope of the Lebedev Physical Institute \citep{Oreshko2012BSA}, with a dispersion measure of $\mathrm{DM}=11\pm1\rm~{pc\,cm^{-3}}$.
We also searched a two-hour archival FAST L-band observation of J2143 obtained under project PT2020\_0173 (PI: Xian Hou)\footnote{\url{https://fast.bao.ac.cn/}}.
Using \texttt{PulsarX} \citep{Men2023PulsarX}, we dedispersed the data at trial DMs ranging from $3$ to $30\,\mathrm{pc\,cm^{-3}}$, with finer sampling near the reported DM, and folded each time series at the X-ray spin period $P$.
No pulsations were detected above $5\sigma$, corresponding to a nominal upper limit of $0.45\,\mu\mathrm{Jy}$ on the period-averaged pulsed flux density, estimated using the pulsar radiometer equation assuming a $2\%$ duty cycle.
These observations hint that J2143 may exhibit bursting behavior in the radio band without persistent periodic radio pulsations.

Early optical observations identified a candidate counterpart to J2143 \citep{ref_PAV077,Schwope2009J2143}, and subsequent HST observations revealed a substantial UV-O excess relative to the extrapolation of the X-ray blackbody spectrum \citep{Kaplan2011OpticalUV}. 
More recently, using five-band HST photometry spanning $0.14$--$1.7\,\mu\mathrm{m}$, \citet{Pavlov2026J2143} found that the UV emission is consistent with the RJ tail of a thermal spectrum, whereas a power-law component ($f_\nu\propto\nu^{\alpha_{\rm opt}}$, $\alpha_{\rm opt}\simeq-0.8$) dominates the optical and near-infrared emission.

With the fiducial distance $d=260\rm~pc$ adopted by \citet{Pavlov2026J2143}, the luminosity of the power-law component is $L_{\rm PL,\,1\text{--}10\rm~eV}\simeq8\times10^{27}(d/260\rm~pc)^{2}\rm~erg\,s^{-1}$. 
If powered by rotational energy loss, this corresponds to an efficiency of $\eta_{\rm rot}\equiv L_{\mathrm{PL},\,1\text{--}10\rm~eV}/\dot{E}_{\mathrm{rot}}\simeq4\times10^{-3}(d/260\rm~pc)^{2}I_{45}^{-1}$, which is relatively high for a rotation-powered compact star. 
Furthermore, the power-law component may cut off at higher energies, because an unbroken extrapolation into the X-ray band would exceed the reported $2$--$4\rm~keV$ upper limits \citep{ref_PAV012_Dessert}.

The X-ray spectrum of J2143 consists of a thermal continuum with two blackbody components and several absorption features. 
Following the discovery of J2143 in ROSAT observations, \citet{Zane2005J2143} described its spectrum obtained by XMM-Newton \citep{Jansen2001} with a blackbody continuum at $kT\simeq100\rm~{eV}$ and an absorption feature near $0.7\rm~{keV}$. 
\citet{Schwope2009J2143} subsequently considered a cooler blackbody component with $kT_{\rm cool}=40\,\mathrm{eV}$ to account for the optical excess. 
By jointly fitting the HST photometry and XMM-Newton spectra, \citet{Pavlov2026J2143} modeled the thermal continuum with two blackbody components at temperatures of $kT_{\rm hot}\simeq106\rm~eV$ and $kT_{\rm cold}\simeq45\rm~eV$, together with two absorption features and a separate power-law component accounting for the optical and infrared emission.

The absorption features of J2143 are also fascinating.
Earlier X-ray observations confirmed an absorption feature near $0.75\,\mathrm{keV}$ and provided tentative evidence for a second feature near $0.4\,\mathrm{keV}$
\citep{Cropper2007J2143,Kaplan2009J2143}.
More recently, \citet{ManciniPires2023eROSITA} reported
three absorption features near $0.39$, $0.55$, and $0.74\rm~keV$ 
based on a joint analysis of XMM-Newton EPIC-pn data and four eROSITA observations of J2143, obtained between December 2019 and November 2021.
They modeled these features with Gaussian absorption components superimposed on a two-blackbody continuum.
Among these, the candidate absorption feature at $0.55\rm~keV$ is less prominent, as shown in Figure~2(a) of \citet{ManciniPires2023eROSITA}.

\subsection{A Synchrotron Scenario for the Power-law Component}\label{subsect:power-law}
To explain the power-law component, we first consider thermal emission in both the optically thick and optically thin regimes. 

For the optically thick case, we consider a multi-temperature blackbody disk with a temperature profile $T(r)=T_{\rm in}(r/r_{\rm in})^{-p}$, adopting $p=0.535$ motivated by the observed spectral slope. 
Keeping the two stellar blackbody components fixed, our fit to the five-band HST photometry yields a projected inner radius of $9.6\times10^6~\mathrm{cm}$ and inner- and outer-edge temperatures of $1.22\times10^4$ and $2.68\times10^3~\mathrm{K}$, respectively ($\chi^2=5.83$ for two nominal degrees of freedom).
Despite the reasonable fit, for moderate inclinations the inferred inner edge lies well inside the co-rotation radius, $r_{\rm co}=(GMP^2/4\pi^2)^{1/3}\simeq7.5\times10^8~\mathrm{cm}$ for $M=1.4M_\odot$. 
In this regime, the disk is expected to spin up the star, so an additional braking torque would be required to account for the observed spin-down.

\begin{figure}[t]
    \centering
    \includegraphics[width=0.9\linewidth]{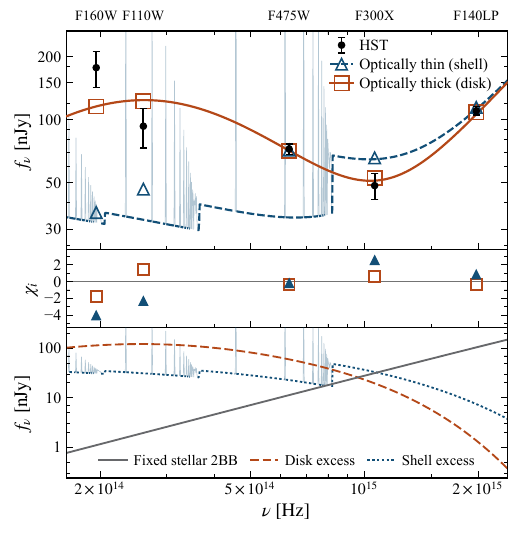}
    \caption{Comparison of the two thermal emission models with the HST photometry.
    Top: HST photometry (black circles with $1\sigma$ errors)
    and total spectra for the optically thick disk (orange) and
    optically thin shell (blue) models. Squares and triangles denote
    the respective bandpass-averaged model flux densities.
    Middle: Normalized residuals,
    $\chi_i=(f_{\nu,\mathrm{model}}-f_{\nu,\mathrm{obs}})/\sigma_{i,\mathrm{obs}}$.
    Bottom: Fixed stellar two-blackbody spectrum (gray)
    and the additional emission from the disk (orange dashed)
    and shell (blue dotted).}
    \label{fig:thermal_diagnostic}
\end{figure}

For the optically thin case, we use Cloudy (version C25.00\_rc2; \citealt{Gunasekera2025Cloudy}) to model a hydrogen shell photoionized by the central star. 
We adopt a radial density profile $n_{\rm H}(r)=n_{\rm H,in}(r/r_{\rm in})^{-p_n}$ and vary the inner and outer radii, $n_{\rm H,in}$, and $p_n$ to fit the HST photometry.
Even the best-fitting model has $\chi^2=28.8$ for one nominal degree of freedom and substantially underpredicts the near-infrared flux (Figure~\ref{fig:thermal_diagnostic}).

We thus consider synchrotron emission from a population of relativistic electrons with a power-law energy distribution, $\mathrm{d}N/\mathrm{d}\gamma=N_0\gamma^{-p}$ ($\chi^2=12.14$ for the reference configuration, see Table~\ref{tab:j2143_configuration}).

Another key question is where these emitting particles originate.
Given the long spin period of J2143, magnetospheric pair production may be inefficient\mbox{\citep{ChenRuderman1993DeathValley}}.
We therefore consider a scenario in which the particles are supplied by an accretion inflow.

Our model consists of three components: an emission region near the magnetospheric radius $r_{\rm m}$, an inflow that transports matter to this region, and a remnant debris disk that serves as a long-term mass reservoir.
X-ray irradiation drives the sublimation of debris in the disk, supplying gas to the inflow.
We consider a propeller regime ($r_{\rm m}>r_{\rm co}$) in which the interaction between the magnetosphere and the inflow dominates the stellar spin-down. 
A fraction of the rotational power dissipated near $r_{\rm m}$ accelerates synchrotron-emitting electrons to relativistic energies.
As we demonstrate below, satisfying both the dynamical and radiative constraints requires a relatively weak dipole magnetic field $B_{\rm dip,*}$.

\subsubsection{The Synchrotron Emission Region}
The power-law component follows $f_\nu\propto\nu^{\alpha_{\rm opt}}$, with a spectral slope $\alpha_{\rm opt}\simeq-0.8$ and a total luminosity $L_{\rm PL,1\text{--}10\,eV}\simeq8\times10^{27}(d/260\rm~pc)^{2}\rm~erg\,s^{-1}$ \citep{Pavlov2026J2143}. 
We interpret this power law as synchrotron emission and adopt $B_{\rm em}=100\rm~G$ as a reference magnetic field in the emission region. 
To meet the frequency requirement, the characteristic synchrotron frequency $\nu_c$ averaged over isotropic pitch angles is
\begin{align}
\langle\nu_c\rangle &= 3.3\times10^{14} \left(\frac{B_{\rm em}}{100\,{\rm G}}\right) \left(\frac{\gamma}{10^3}\right)^2 {\rm Hz}.
\end{align}

A characteristic electron number can be estimated by comparing the observed luminosity $L_{\rm PL,1\text{--}10\,\mathrm{eV}}$ with the total synchrotron power of an electron at the representative frequency while considering the averaged pitch angles: 
\begin{align}
\langle P_{\rm syn} \rangle &= \frac{2e^4B_{\rm em}^2\gamma^2}{3m_e^2c^3}\langle\sin^2\vartheta\rangle \nonumber\\
&\simeq 3.2\times10^{-5}
\left(\frac{B_{\rm em}}{100\,{\rm G}}\right)
\left(\frac{\langle\nu_c \rangle}{10^{15}\,{\rm Hz}}\right)
\rm~erg\,s^{-1},\nonumber\\
N_{\rm nt} &\simeq \frac{L_{\rm PL,1\text{--}10\,eV}}{\langle P_{\rm syn} \rangle} \simeq 2.4\times10^{32}(d/260\rm~pc)^{2}.
\end{align}

To model radiative cooling more precisely, we adopt a residence time of $t_{\rm res}=15\,\mathrm{s}$ for the reference configuration (see Appendix~\ref{app:residence_time}), which is shorter than the synchrotron cooling time $t_{\rm syn}\equiv6\pi m_ec/(\sigma_{\rm T}B_{\rm em}^2\gamma)\simeq77 (\frac{\gamma}{10^3})^{-1}(\tfrac{B_{\mathrm{em}}}{100\mathrm{G}})^{-2}\,\mathrm{s}$.

The required power-law slope can be produced by magnetic reconnection.
Electron-proton reconnection simulations yield an injected power-law index $p_{\rm inj}\simeq1.9+0.7/\sqrt{\sigma_{\rm i}}$ and an electron energy partition fraction $q_e\simeq[1+\sqrt{\sigma_{\rm i}/(10+\sigma_{\rm i})}]/4$, where $q_e$ is the electron share of the dissipated energy \citep{Werner2018Reconnection}. 
Defining $m_b=(A/Z)m_p$ as the ion mass per electron and taking $B_{\rm rec}=B_{\rm em}$, we express the upstream magnetizations for ions and electrons as
\begin{equation}
\sigma_{\rm i}=\frac{B_{\rm rec}^2}{4\pi m_b n_{e}c^2},
\qquad \sigma_{\rm e}=\frac{m_b}{m_e}\sigma_{\rm i},
\end{equation}
where $n_{e}$ is the electron number density in the reconnection region. Applying these prescriptions with a typical composition ($A/Z\simeq 2$) and $\sigma_{\rm i}=1$ yields $p_{\rm inj}=2.6$, $\sigma_{\rm e}\simeq 3.7\times10^{3}$, and $q_e=0.325$. Slow-cooling synchrotron emission then produces $\alpha_{\rm opt}=-(p_{\rm inj}-1)/2=-0.8$, consistent with the observed slope. Moreover, the cutoff requirement at $2\text{--}4\rm~keV$ corresponds to $\gamma_{\rm cut}\leq 3.8\times10^4$, which is consistent with the cutoff Lorentz factor $\gamma_{\rm cut}$ of a few $\sigma_{\rm e}$ found in simulations.

Table~\ref{tab:j2143_configuration} summarizes our illustrative reference configuration.
Adopting a mean injected Lorentz factor $\bar{\gamma}\sim500$ and accounting for the full electron energy distribution, we obtain a more accurate estimate of $N_{\rm nt}\simeq4.0\times10^{33}$ and an effective power-law slope $\alpha_{\rm opt}\simeq-0.74$.

Maintaining this emission requires an inflow that supplies an electron injection rate $\dot N_{\rm inj}$, an accelerated electron power $P_e$, and a non-thermal mass-supply rate $\dot M_{\rm nt}$:
\begin{align}
    \dot N_{\rm inj}&=\frac{N_{\rm nt}}{t_{\rm res}},\nonumber\\
    P_e&=\dot N_{\rm inj}(\bar\gamma-1) m_ec^2,\nonumber\\
    \dot M_{\rm nt}&=m_b\dot N_{\rm inj}.
\end{align}

\begin{table*}[t]
\centering
\small
\setlength{\tabcolsep}{4pt}
\caption{Adopted Parameters for the Reference Configuration.}
    \label{tab:j2143_configuration}
    \begin{tabular}{@{}p{0.44\linewidth}p{0.18\linewidth}p{0.32\linewidth}@{}}
    \toprule
    Parameter & Symbol & Adopted value\\
    \midrule
    \multicolumn{3}{@{}l}{\textit{Stellar parameters}}\\
    Stellar mass & $M$ & $1.4M_\odot$\\
    Stellar radius & $R_*$ & $1.2\times10^6\ {\rm cm}$\\
    Moment of inertia & $I$ & $1.43\times10^{45}\,\mathrm{g\,cm^2}$\\
    Spin period & $P$ & 9.428 s\\
    Spin-down rate & $\dot P$ & $4.145\times 10^{-14} \,\mathrm{s\,s^{-1}}$\\
    Spin-down dipole magnetic field & $B_{\rm sd,ref}$ & $1.38\times 10^{13} \,\mathrm{G}$\\

    \midrule
    \multicolumn{3}{@{}l}{\textit{Synchrotron emission}}\\
    Emission-region magnetic field & $B_{\rm em}$ & $100\,\mathrm{G}$\\
    Upstream ion magnetization & $\sigma_{\rm i}$ & $1$\\
    Residence time & $t_{\rm res}$ & $15\rm~s$\\
    Mean injected Lorentz factor & $\bar{\gamma}$ & $501$\\
    
    \midrule
    \multicolumn{3}{@{}l}{\textit{Inflow}}\\
    Magnetic-field ratio & $\zeta$ & $0.5$\\
    Viscosity parameter & $\alpha_{\rm vis}$ & $0.1$\\
    Effective adiabatic index & $\Gamma_{\rm eff}$ & $1.5$\\
    
    \midrule
    \multicolumn{3}{@{}l}{\textit{Debris reservoir}}\\
    Representative fragment radius & $a_0$ & $3\times10^6\ {\rm cm}$\\
    Solid density & $\rho_s$ & $7\ {\rm g\,cm^{-3}}$\\
    \bottomrule
    \end{tabular}
\end{table*}

\subsubsection{The Mass Transport}
The inflow acts as a mass-transport structure with a mass-inflow rate $\dot M>\dot M_{\rm nt}$, carrying matter from the outer reservoir to the synchrotron emission region. Its inner boundary lies at the magnetospheric radius $r_{\rm m}$. In our scenario, we have $r_{\rm m}>r_{\rm co}$, placing J2143 in the propeller regime, and the magnetic field transfers stellar angular momentum to the inflowing matter around $r_{\rm m}$ and drives mass ejection. This mechanism can account for the observed spin-down, corresponding to a braking torque of $N_*=2\pi I\dot P/P^2\sim3\times10^{30}I_{45}\rm~erg$.

To describe the dynamics of the inflow, we adopt a steady, optically thin, geometrically thick disk with an $\alpha$-viscosity prescription $\nu_{\rm vis}=\alpha_{\rm vis}c_sH$, where $\alpha_{\rm vis}$ is the viscosity parameter, $c_s$ is the sound speed, and $H$ is the scale height of the disk \citep{ShakuraSunyaev1973alphadisc}. We adopt an effective adiabatic index of $\Gamma_{\rm eff}=1.5$. In the limit of negligible radiative cooling, the self-similar structure is characterized by the dimensionless coefficients $b=\Omega/\Omega_K$ and $\theta=c_s^2/v_K^2$, where $v_K=(GM/r)^{1/2}$ and $\Omega_K=v_K/r$ \citep[equations~(7)-(9) and~(11)]{NarayanYi1994}:
\begin{align}
&j(r)=b\sqrt{GMr},\quad
u=-v_r=u_0v_K,\quad
u_0=\tfrac{3}{2}\alpha_{\rm vis}\theta, \nonumber\\
&c_s^2=\theta GM/r,\quad H=\sqrt{\theta}\,r,\quad
\dot M=4\pi rH\rho u, \nonumber\\
&b^2+\tfrac52\theta+\tfrac{1}{2}u_0^2=1,\qquad
b^2=\frac{2\theta}{3}
\left(\frac{1}{\Gamma_{\rm eff}-1}-\frac{3}{2}\right).
\label{eq:inflow}
\end{align}

We attribute the observed spin-down to the propeller-driven ejecta. At the inner boundary $r_{\rm m}$, we assume approximately co-rotating ejecta with specific angular momentum $j_{\rm ej}=\Omega_*r_{\rm m}^2$. 
Neglecting the net inward angular-momentum flux ($j_0\simeq0$), we obtain $\mathcal G_{\rm m}\simeq\dot Mj_{\rm m}$. Approximating the mass ejection rate as $\dot M_{\rm ej}\simeq\dot M$, we express the braking torque exerted by the flow as
\begin{align}
N_{\rm m}&=\dot M(j_{\rm ej}-j_{\rm m})+\mathcal G_{\rm m}
\simeq\dot M\Omega_*r_{\rm m}^2\nonumber\\
&=f_{\rm m}N_*.
\label{eq:torque}
\end{align}
Here $\Omega_*=2\pi/P$ is the spin angular velocity of J2143, $j_{\rm m}=j(r_{\rm m})$ denotes the specific angular momentum of the inflow at $r_{\rm m}$, and $f_{\rm m}=\frac{N_{\rm m}}{N_{*}}=1-\left(\frac{B_{\rm dip,*}}{B_{\rm sd,ref}}\right)^2 $ is the fraction of the observed spin-down torque attributed to the ejecta. For the reference configuration, we adopt $f_{\rm m} \simeq1$.

To estimate $r_{\rm m}$, we adopt an approximate pressure-balance condition \citep{Lii2014Propeller}:
\begin{equation}
\rho_{\rm m}(c_{s,\rm m}^2+u_{\rm m}^2)
=\frac{B_{\rm dip}^2(r_{\rm m})}{8\pi}.
\label{eq:boundary}
\end{equation}
Here $B_{\rm dip}(r)=\mu_{\rm dip}/r^3$ is the dipole magnetic field, and $\zeta=B_{\rm em}/B_{\rm dip}(r_{\rm m})$ relates the emission-region field to the dipole field at the magnetospheric boundary. For a typical estimate of $r_{\rm m}$, we adopt $\zeta\simeq0.5$.

Using the reference configuration in Table~\ref{tab:j2143_configuration}, we obtain $r_{\rm m}\simeq1.1\times10^9\rm~cm$, $\dot M\simeq5.2\times10^{12}\rm~g\,s^{-1}$, and $\rho_{\rm m}\simeq2.7\times10^{-14}\rm~g\,cm^{-3}$. As shown in Figure~\ref{fig:ref_spec}, the thermal luminosity of the inflow is $L_{{\rm inflow,thermal},1\text{--}10\,{\rm eV}}\sim10^{24}\rm~erg\,s^{-1}$, well below the observed power-law component. Dynamically, the reference solution satisfies $r_{\rm m}>2^{1/3}r_{\rm co}$, meeting the centrifugal escape condition for co-rotating ejecta. Only a small fraction ($\dot M_{\rm nt}/\dot M\simeq1.8\times10^{-4}$) of the inflowing mass enters the synchrotron emission region.

Regarding the energy budget, the remaining available shear power after accounting for the energy carried away by the ejecta is
\begin{align}
P_{\rm shear}&=\Omega_*N_{\rm m}
-\frac{\dot M(j_{\rm ej}^2-j_{\rm m}^2)}{2r_{\rm m}^2}
-\Omega_{\rm m}\mathcal G_{\rm m},\nonumber\\
\eta_{\rm nt}&=\frac{P_e}{q_eP_{\rm shear}}.
\label{eq:power}
\end{align}
The reference configuration yields $P_{\rm shear}\simeq1.34\times10^{30}\rm~erg\,s^{-1}$ and $\eta_{\rm nt}\simeq0.25$.

\subsubsection{Debris Disk as a Faint Remnant Reservoir}
Motivated by the irradiated debris disk proposed for 4U~0142+61 \citep{Wang2006Debris}, we consider whether a remnant debris disk can sustain the inferred mass inflow over an extended period while remaining faint in the observed bands.

Assuming a constant inflow rate $\dot M$ over one characteristic age $\tau_c$ and neglecting mass recycling, we obtain the following minimum initial reservoir mass:
\begin{equation}
M_{\rm res,min}=\frac{\dot M \tau_c}{f_{\rm del}},
\label{eq:j2143_reservoir}
\end{equation}
where $f_{\rm del}\leq1$ is the fraction of reservoir material delivered to the inflow and we adopt $f_{\rm del}=1$ to estimate the minimum of the disk mass. 
With the inflow rate $\dot{M}$ from the reference configuration and $\tau_c\simeq 3.6\times10^6\rm~yr$, the minimum mass is estimated as $M_{\rm res,min}\simeq5.9\times10^{26}f_{\rm del}^{-1}\rm~g$.

We estimate the characteristic gas-loading radius $R_d$ using a thermal sublimation model for irradiated debris \citep{Steckloff2021Sublimation}.
For directly illuminated, approximately isothermal spherical debris with negligible vapor back-pressure, energy and mass balance yield
\begin{align}
\frac{L_*}{16\pi R_d^2}
&=\sigma_{\rm SB}T_d^4+\ell_{\rm sub}J_{\rm sub}(T_d),
\nonumber\\
\dot M&=f_{\rm del}A_{\rm sub}J_{\rm sub}(T_d).
\label{eq:j2143_reprocessing}
\end{align}
Here $L_*\simeq 6.5\times10^{31}\rm~erg\,s^{-1}$ is the bolometric thermal luminosity of J2143, $\ell_{\rm sub}$ is the latent heat of sublimation per unit mass, $T_d$ is the characteristic temperature at $R_d$, $A_{\rm sub}$ is the total surface area of the sublimating bodies, and $J_{\rm sub}$ is the sublimation mass flux per unit surface area, calculated following \citet[Appendix~A]{Steckloff2021Sublimation}.
 
Since only a fraction of the debris disk participates in sublimation, we estimate $A_{\rm sub}$ using the sublimation-front model of \citet{RafikovGarmilla2012}.
We assume that sublimation is concentrated in a directly irradiated inner rim with an optical depth $\tau\simeq 1$. 
Adopting their approximation that the full vertical thickness of the rim is comparable to the local fragment radius, we obtain a total sublimating surface area of $A_{\rm sub}\simeq (16\pi/3)R_d a_0$, where $a_0$ is the representative fragment radius.
We model the cooler outer disk as a uniform annulus extending from $R_d$ to $2R_d$, with a vertical thickness of $a_0$, heated by stellar radiation transmitted through the inner rim.

For the reference configuration (Table~\ref{tab:j2143_configuration}), we assume pure iron fragments with $a_0=3\times10^{6}\,\mathrm{cm}$ and adopt $f_{\rm del}=1$, yielding $T_d\simeq1425\,\mathrm{K}$ and $R_d\simeq7.5\times10^{10}\,\mathrm{cm}$.
The bolometric luminosity of the isothermal rim is $L_{\rm rim}=A_{\rm sub}\sigma_{\rm SB}T_d^4\simeq8.8\times10^{26}\,\mathrm{erg\,s^{-1}}$.
In the $1$--$10\,\mathrm{eV}$ band, the rim contributes $3.1\times10^{25}\,\mathrm{erg\,s^{-1}}$, only $0.39\%$ of the inferred power-law luminosity.

\subsubsection{Parameters in the Model}

Given the limited number of HST photometric measurements and the degeneracies among the physical parameters, we adopt the illustrative reference configuration summarized in Table~\ref{tab:j2143_configuration}, which satisfies the dynamical and radiative constraints of our synchrotron model, rather than seeking a unique best-fitting solution.
We adopt the timing parameters $P=9.428\rm~s$ and $\dot P=4.145\times10^{-14}\rm~s\,s^{-1}$ from \citet{BogdanovHo2024Timing}, while the fiducial distance $d=260\rm~pc$, foreground extinction $A_V=0.12\rm~mag$, and hydrogen column density $N_{\rm H}=3.5\times10^{20}\rm~cm^{-2}$ are taken from \citet{Pavlov2026J2143}.

\begin{figure*}[t]
  \centering
  \begin{minipage}[b]{0.53\linewidth}
    \centering
    \includegraphics[width=\linewidth]{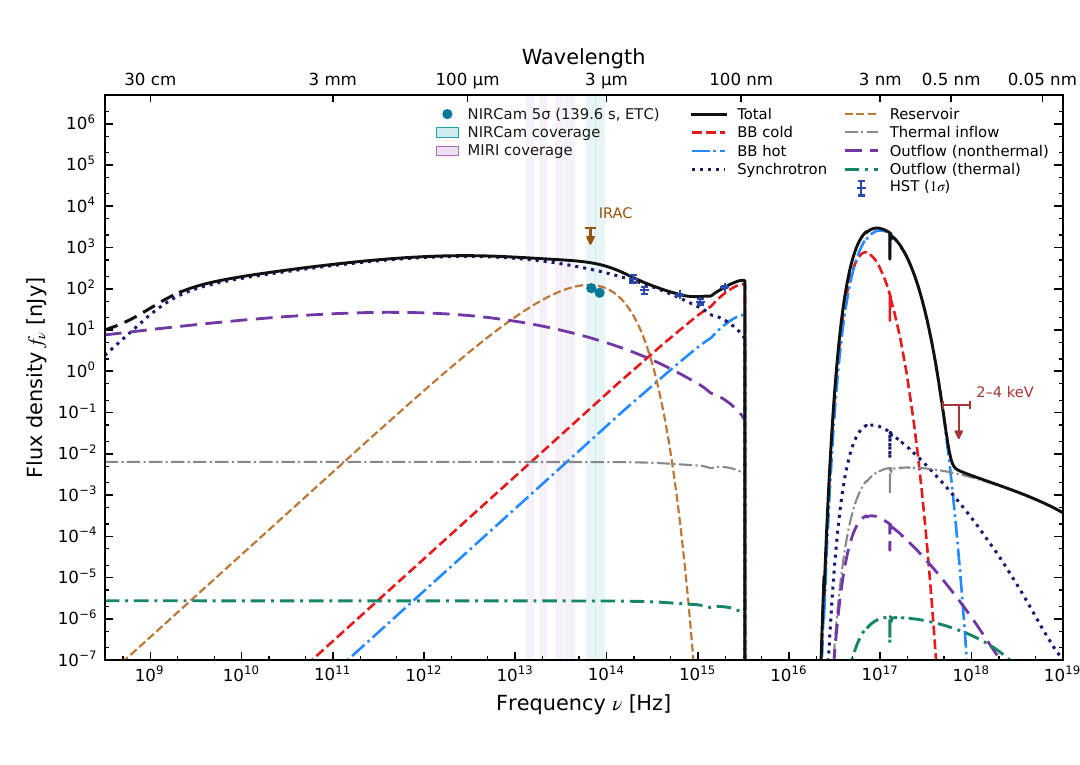}
  \end{minipage}\hfill
  \begin{minipage}[b]{0.43\linewidth}
    \centering
    \includegraphics[width=\linewidth]{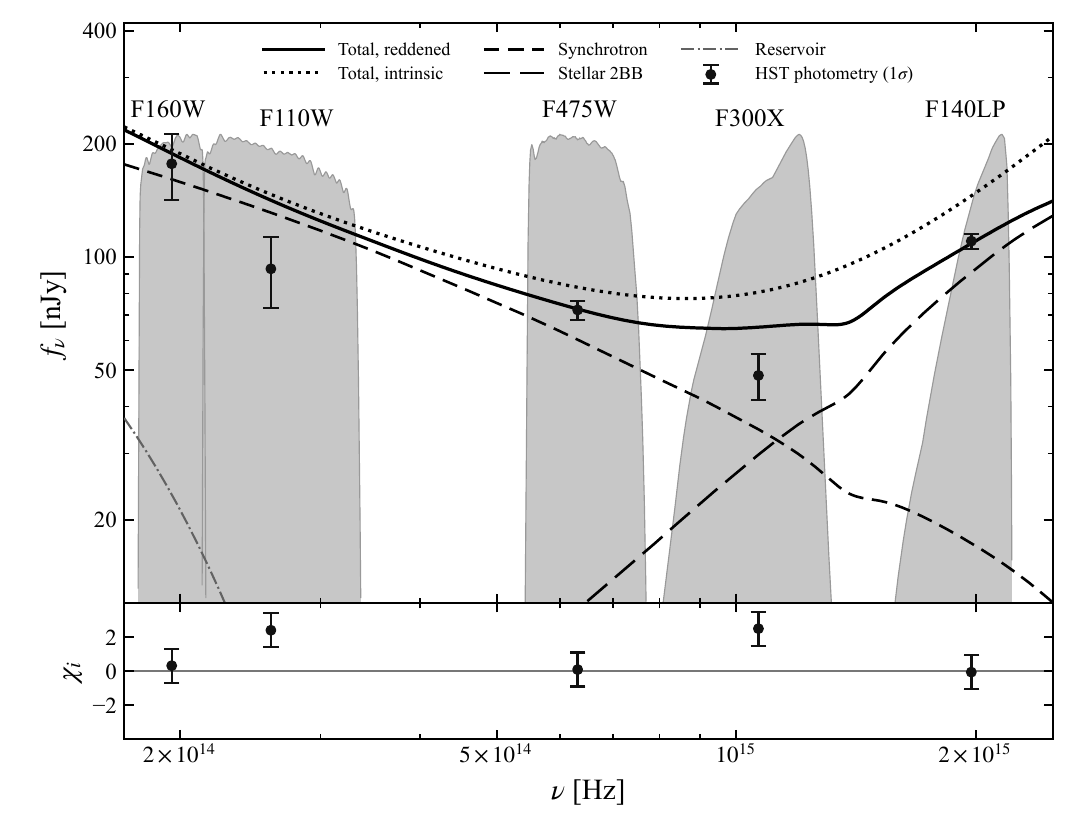}
  \end{minipage}
    \caption{
    Left: Broadband model spectrum and its individual components for the reference configuration, including interstellar extinction and X-ray absorption modeled with \texttt{CCM89} \citep{Cardelli1989Extinction} and \texttt{tbabs} \citep{Wilms2000}, respectively.
    The colored vertical bands indicate the nominal frequency coverage of the half-maximum passbands of the NIRCam and MIRI filters.
    The filled circles indicate the $5\sigma$ point-source sensitivities in F356W and F444W calculated using the JWST ETC for a single $139.6\,\mathrm{s}$ full-frame NIRCam exposure (BRIGHT1 readout pattern, seven groups, and one integration; \citealt{jwst_STScI2016JDox}), assuming a medium background.
    Right: HST observational data and the synthesized spectrum in the HST bands. 
    The gray shaded regions show the HST filter throughputs, and the lower panel shows the normalized residuals $\chi_i$.
    The HST data points and blackbody model in both panels are from \citet{Pavlov2026J2143}. We adopt their fiducial extinction of $A_V=0.12$, corresponding to $E(B-V)=0.039$ for $R_V=3.1$.
    The adopted $2\text{--}4\,\mathrm{keV}$ flux constraint is based on the H90 atmosphere model of \citet{ref_PAV012_Dessert}, and the IRAC upper limit is from \citet{ref_PAV057}.
    }
    \label{fig:ref_spec}
\end{figure*}

Figure~\ref{fig:ref_spec} shows the synthesized spectrum for the reference configuration, including two radiative components from the outflow: non-thermal emission from escaping relativistic electrons and thermal bremsstrahlung from the bulk of the ejected gas.
For this illustrative configuration, the synthesized spectrum yields $\chi^2=12.14$ for the five-band HST photometry.

The predicted flux densities in the NIRCam F356W and F444W bands are well above the single-exposure sensitivities shown in the left panel of Figure~\ref{fig:ref_spec}.
Thus, even a single full-frame exposure in each filter would provide a direct test of the predicted infrared spectrum.

\subsubsection{The Dipole Magnetic Field}
We perform a five-dimensional grid scan over the equatorial surface dipole field $B_{\rm dip,*}\equiv B_{\rm dip}(R_*)$, $\zeta$, $\alpha_{\rm vis}$, $\Gamma_{\rm eff}$, and
$\eta_{\rm syn}\equiv t_{\rm res}/t_{\rm syn}(\gamma_{\rm ref})$, where $\gamma_{\rm ref}=[4\pi m_ec\nu_{\rm ref}/(3eB_{\rm em})]^{1/2}$ is defined at the reference synchrotron frequency $\nu_{\rm ref}=10^{15}\,\mathrm{Hz}$ for a pitch angle of $90^\circ$.

For each configuration, we solve the torque and pressure balance equations for $r_{\rm m}$ and obtain $B_{\rm em}=\zeta B_{\rm dip,*}(R_*/r_{\rm m})^3$.
We retain only configurations that satisfy the dynamical and spectral constraints and meet the energy, particle supply, and confinement requirements.
Among the physically admissible configurations sampled in our grid searches, the minimum $\chi^2_{\rm HST}$ is $11.15$, only modestly below the value of $12.14$ for the reference configuration.

\begin{figure}[t]
    \centering
    \includegraphics[width=0.8\linewidth]{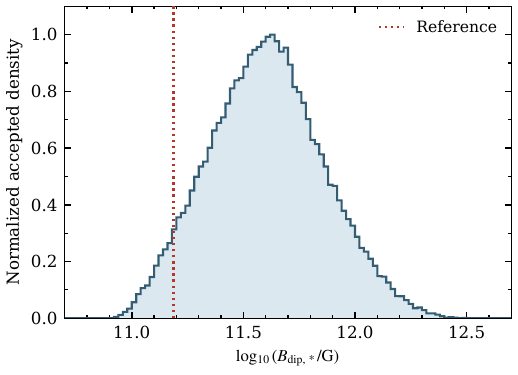}
    \caption{
    Peak-normalized distribution of accepted configurations for uniform sampling in $\log_{10}(B_{\rm dip,*}/\mathrm{G})$ with a spacing of $0.02$ dex. The red dotted line marks the reference configuration.
    }
    \label{fig:grid_scan}
\end{figure}

Figure~\ref{fig:grid_scan} shows the distribution of $B_{\rm dip,*}$ among accepted configurations for $\bar\gamma=501$.
In the scan, no grid point with $B_{\rm dip,*}\geq3.1\times10^{12}\,\mathrm{G}$ satisfies all constraints.
Additional scans with different values of $\bar\gamma$ yield a maximum accepted field of $3.72\times10^{12}\,\mathrm{G}$, leaving our main conclusion unchanged.
In the propeller-dominated limit ($f_{\rm m}\simeq1$), we obtain $B_{\rm dip,*}\propto B_{\rm em}^{-1/3}$ for fixed $\zeta$, $\alpha_{\rm vis}$, and $\Gamma_{\rm eff}$ (see Appendix~\ref{app:dipole_scaling}).
Thus, a stronger surface dipole implies a weaker magnetic field in the emission region, making it increasingly difficult to reproduce the observed power-law luminosity within the available power and volume.

The inferred upper bound on $B_{\rm dip,*}$ is consistent with propeller-dominated spin-down.
Our model would be ruled out by a precise measurement of a high dipole magnetic field, whereas a weaker field would satisfy this constraint and support our scenario.
In Section~\ref{sect:abs}, we therefore investigate whether the observed absorption features can independently constrain the magnetic field of J2143.

\section{To probe the magnetic field with absorption features}\label{sect:abs}
The X-ray absorption features described in Section~\ref{subsect:basic} offer an independent probe of the surface magnetic field of J2143.
A proton cyclotron interpretation of the feature near $0.7\,\mathrm{keV}$ \citep{Zane2005J2143} implies a strong local magnetic field, but does not directly constrain the stellar dipole field.
Here, we explore the electron sea oscillation model as an alternative interpretation and examine its consistency with our propeller scenario.

\subsection{The Electron Sea Oscillation}\label{subsect:elec sea}
This is the era of multi-messenger astronomy in which the equation of state of supra-nuclear matter is among the biggest questions, and the concept of strange matter~\citep[e.g.,][]{Xia2025} is one of the competing approaches to the solution.
\citet{Xu2012Hydrocyclotron} argued that the absorption features may arise from collective oscillations of electrons on the surface of a bare strangeon star.
In this model, the surface of a bare strangeon star contains a thin layer of electrons (hereafter the electron sea) that supports hydrocyclotron oscillations in the surface magnetic field $B_{\rm s}$.
The angular frequencies of these oscillations and the corresponding redshifted photon energies are given by
\citep[see][Eq.~(19)]{Xu2012Hydrocyclotron}
\begin{equation}
    \omega(\ell)=\frac{\omega_c}{\ell(\ell+1)},\qquad
    E_\ell^\infty=\frac{\hbar\omega(\ell)}{1+z},
\end{equation}
where $\omega_c=eB_{\rm s}/(m_ec)$, $\ell\geq1$ is the spherical harmonic degree, and $z$ is the gravitational redshift.
By fitting the candidate absorption features of \citet{ManciniPires2023eROSITA}, we constrain $B_{\rm s}/(1+z)$, as shown in Table~\ref{tab:cyclotron_hydrowave}.

\begin{table*}[t]
    \centering
    \caption{Comparison of the observed absorption features with those predicted by the electron sea model.}
    \label{tab:cyclotron_hydrowave}
    \small
    \setlength{\tabcolsep}{3pt}
    \begin{tabular*}{\linewidth}{@{\extracolsep{\fill}}lcccc@{}}
        \toprule
        Model & Mode 1 & Mode 2 & Mode 3 & Energy scale \\
        \midrule
        Observed features
        & $0.392\,\mathrm{keV}$
        & $0.548\,\mathrm{keV}$
        & $0.735\,\mathrm{keV}$
        & \\
        & & \textit{(candidate)} & & \\
        \midrule
        Hydrodynamical oscillations
        & $E_c^\infty/56\;(\ell=7)$
        & $E_c^\infty/42\;(\ell=6)$
        & $E_c^\infty/30\;(\ell=5)$
        & $E_c^\infty=\hbar\omega_{c}/(1+z)=22.3\,\mathrm{keV}$ \\
        & $(0.398\,\mathrm{keV})$
        & $(0.531\,\mathrm{keV})$
        & $(0.743\,\mathrm{keV})$
        & \\
        \bottomrule
    \end{tabular*}

    \par\smallskip
    \begin{minipage}{\linewidth}
        \footnotesize\raggedright
        \textit{Note.} 
        The observed line energies constrain $B_{\rm s}/(1+z)\simeq1.93\times10^{12}\,\mathrm{G}$.
        For $M=1.4M_\odot$ and $R_*=12\,\mathrm{km}$, the gravitational redshift correction, $1+z=(1-\tfrac{2GM}{R_*c^2})^{-1/2}\simeq1.235$, yields $B_{\rm s}\simeq2.38\times10^{12}\,\mathrm{G}$.
    \end{minipage}
\end{table*} 

Neglecting gravitational redshift, we infer a surface magnetic field of $B_{\rm s}\simeq1.9\times10^{12}\,\mathrm{G}$.
Even after applying the redshift correction in Table~\ref{tab:cyclotron_hydrowave}, the inferred field remains well below $B_{\rm sd}\simeq2.0\times10^{13}\,\mathrm{G}$.

Since higher-order multipoles can enhance the local surface magnetic field $B_{\rm s}$, we expect the dipole field $B_{\rm dip,*}$ to be weaker than $B_{\rm s}$.
Consequently, if the electron sea model is valid, magnetic dipole braking alone cannot account for the observed spin-down, which is consistent with our propeller scenario.

Moreover, the electron sea model predicts only the centroid energies, but not the widths and strengths of the absorption features or their dependence on $\ell$.
A nonuniform magnetic field may contribute to the broadening of these features, but the detailed mechanism remains to be clarified.

We also note that other absorption features predicted by the electron sea model, such as those at $0.310\rm~keV$ ($\ell=8$) and $1.115\rm~keV$ ($\ell=4$), are not detected. 
These features may be intrinsically weak or diluted by the finite spectral resolution of the instruments.
Interstellar absorption at $0.310\,\mathrm{keV}$ and the weak thermal continuum at $1.115\,\mathrm{keV}$ may further hinder their detection.

\subsection{Prospective X-ray Observations of the Absorption Features}\label{subsect:abs_check}
An independent test of the magnetic field strength $B_{\rm s}$ inferred from the electron sea model requires verification of the three absorption features.
Among the features reported by \citet{ManciniPires2023eROSITA}, the one near 0.55~keV is less prominent and particularly important to confirm.
Therefore, we perform simulations to investigate the capabilities of current and future X-ray instruments to confirm this additional feature and test our model.

\begin{figure*}[t]
    \centering
    \includegraphics[width=\linewidth]{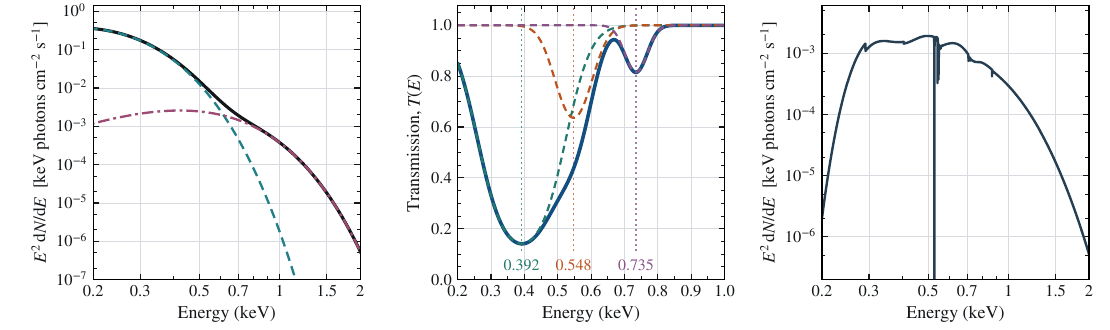}
    \caption{Source model of J2143 used to generate the simulated spectra.
    Left: The intrinsic continuum (solid black). The teal dashed and magenta dash-dotted curves represent the cool and hot blackbody components, respectively.
    Middle: The transmissions of the absorption features centered at 0.392 (green), 0.548 (orange), and 0.735~keV (purple). The solid blue curve shows the combined transmission, $T(E)=\prod_{i=1}^{3} T_i(E)$.
    Right: The incident spectrum including all three features and interstellar absorption, before folding through the instrumental response.}
    \label{fig:source_model}
\end{figure*}

We adopt the 2BB3G spectral model of \citet{ManciniPires2023eROSITA} as the input model, consisting of two blackbody components modified by interstellar absorption and three Gaussian absorption features.
Its parameters are listed in Table~\ref{tab:abs_pires}, and its spectral components are illustrated in Figure~\ref{fig:source_model}.
Although the continuum parameters differ from those of \citet{Pavlov2026J2143} adopted in our broadband model, we retain the original continuum for consistency with the reported absorption-feature parameters.
In particular, we treat the reported line widths as fiducial values for our simulations, since narrower absorption features cannot be ruled out by current observations.

We consider prospective observations with the Follow-up X-ray Telescope (FXT; \citealp{Zhao2024FXT}) aboard Einstein Probe (EP), the main and central arrays of the Hot Universe Baryon Surveyor (HUBS; \citealp{Cui2020HUBS}), and the Superconducting QUantum Detector tEchnology explorer (SQUDE\footnote{\url{https://hubs-mission.cn/en/pathfinder.html}}), the pathfinder for HUBS.
We also consider the X-ray Integral Field Unit (X-IFU; \citealp{Peille2025}) and the Wide Field Imager (WFI; \citealp{Antonelli2024}) aboard NewAthena \citep{Cruise2025}.
The instrument specifications are summarized in Table~\ref{tab:instrument}.
We do not include eXTP in our simulations because the nominal low-energy limit of its Spectroscopic Focusing Array (0.5~keV) lies above the 0.39~keV absorption feature and close to the candidate feature at 0.55~keV \citep{Zhang2025eXTP}.

\begin{table}[t]
    \centering
    \caption{Parameters of the 2BB3G model.}
    \label{tab:abs_pires}
    \small
    \setlength{\tabcolsep}{3pt}
    \begin{tabular*}{\linewidth}{@{\extracolsep{\fill}}ll@{}}
    \toprule
    \multicolumn{2}{@{}l}{\textit{Continuum parameters}} \\
    \midrule
    Parameter & Value \\
    \midrule
    $N_{\rm H}$ & $1.31781\times10^{21}\,\mathrm{cm}^{-2}$ \\
    $kT_{\rm c}$ & $0.0426924\,\mathrm{keV}$ \\
    $K_{\rm c}$  & $2.24930\times10^{7}$ \\
    $kT_{\rm h}$ & $0.107375\,\mathrm{keV}$ \\
    $K_{\rm h}$  & $3884.10$ \\
    \bottomrule
    \end{tabular*}
    
    \par\smallskip
    \begin{tabular*}{\linewidth}{@{\extracolsep{\fill}}lrrr@{}}
    \toprule
    \multicolumn{4}{@{}l}{\textit{Absorption-feature parameters}} \\
    \midrule
    Line & $E_i$ (keV) & $\sigma_i$ (eV) & $S_i$ (eV) \\
    \midrule
    1 & 0.391832 & 85.7261 & 420.723  \\
    2 & 0.547513 & 49.7506 & 56.4191  \\
    3 & 0.734612 & 31.9813 & 16.3421  \\
    \bottomrule
    \end{tabular*}

    \par\smallskip
    \begin{minipage}{\linewidth}
        \footnotesize\raggedright
        \textit{Note.} 
        The parameters are taken from the original spectral fit of \citet{ManciniPires2023eROSITA}, including the line strengths not tabulated in their paper.
        The XSPEC model is \texttt{TBabs*(bbodyrad+bbodyrad)}\allowbreak \texttt{*gabs*gabs*gabs}. 
        Here $E_i$, $\sigma_i$, and $S_i$ denote the centroid energy, Gaussian width, and strength parameter of \texttt{gabs}, respectively.
        Subscripts c and h denote the cool and hot blackbody components. 
        The blackbody normalization is $K=(R_{\rm km}/D_{10})^2$, where $R_{\rm km}$ is the emitting radius in kilometers and $D_{10}$ is the distance in units of $10\,\mathrm{kpc}$.
        \par
    \end{minipage}
\end{table}

\begin{deluxetable*}{lcccc}
\tablecaption{Instrument specifications for prospective X-ray observations.\label{tab:instrument}}
\tablewidth{0pt}
\tablehead{
\colhead{Instrument} &
\colhead{Energy band} &
\colhead{Effective area} &
\colhead{Energy resolution} &
\colhead{Source} \\
& \colhead{(keV)} & \colhead{(cm$^2$)} & \colhead{(eV)} &
}
\startdata
EP/FXT (A+B) & 0.3--10 & 53.8 at 0.548 keV\tablenotemark{a} & 83.6/86.0 at 0.548 keV\tablenotemark{a} & \href{https://epfxt.ihep.ac.cn/analysis}{FXT CALDB v2.0} \\
SQUDE & 0.3--4 & 230 at 1.49 keV & 4 at 0.6 keV & \href{https://hubs-mission.cn/images/flyer_SQUDE_20260302.png}{SQUDE specifications} \\
HUBS main array & 0.1--2 & 500 at 1 keV & 2 & \href{https://hubs-mission.cn/en/introduction.html}{HUBS website} \\
HUBS central array & 0.1--2 & 419.8 at 0.548 keV\tablenotemark{b} & 0.6 & \href{https://hubs-mission.cn/en/introduction.html}{HUBS website}; response files \\
NewAthena/X-IFU & 0.2--12 & 6000 at 1 keV & 4 at 7 keV & \citealp{Cruise2025}; \href{https://x-ifu.irap.omp.eu/x-ifu/key-capabilities/}{X-IFU} \\
NewAthena/WFI & 0.2--15 & 8600 at 1 keV & 170 at 7 keV & \citealp{Cruise2025}; \href{https://www.mpe.mpg.de/ATHENA-WFI/instrument.html}{WFI} \\
\enddata
\tablecomments{The NewAthena effective areas correspond to the adopted scientific requirements, and the WFI energy resolution represents an upper limit.}
\tablenotetext{a}{The specifications on the \href{https://epfxt.ihep.ac.cn/about}{FXT website} are given as design requirements and performance goals rather than unique nominal values.
We therefore derive these values from the FXT CALDB v2.0 response files adopted in this work. 
The effective area is summed over both modules, while the energy resolutions are given separately for FXTA and FXTB.}
\tablenotetext{b}{As no separate nominal effective area is specified for the central array, we derive it from the response files provided by the HUBS collaboration (ARF: v20201227; RMF: v20181130).}
\end{deluxetable*}

For each instrument configuration, we fold the incident source spectrum through the instrumental response using \texttt{XSPEC} \citep{Arnaud1996} and generate Poisson realizations of the expected counts in each detector channel.
We neglect the background in these simulations and consider the statistical precision under source-dominated conditions.
All spectra are fitted using the Cash statistic \citep{Cash1979} on the native detector channels over 0.3--2.0~keV for FXT and SQUDE, and 0.2--2.0~keV for HUBS and NewAthena. The spectra from the two FXT modules are fitted jointly and summed for display.
During fitting, the centroid energies of the three absorption features are restricted to 0.30--0.46, 0.46--0.64, and 0.64--0.90~keV, respectively, based on their identification in previous observations, while their widths, strengths, and continuum parameters are allowed to vary.

We first examine whether the absorption feature near 0.55~keV can be distinguished from the other spectral components.
For each instrument configuration, we generate 20 independent realizations of the 2BB3G spectrum and fit each realization with both the 2BB2G and 2BB3G models.
In the former, the middle absorption feature is omitted, while the continuum and the two remaining features are allowed to adjust.
We quantify the improvement in the fit by $\Delta C=C_{\rm 2BB2G}-C_{\rm 2BB3G}$.

\begin{figure*}[t]
    \centering
    \includegraphics[width=\linewidth]{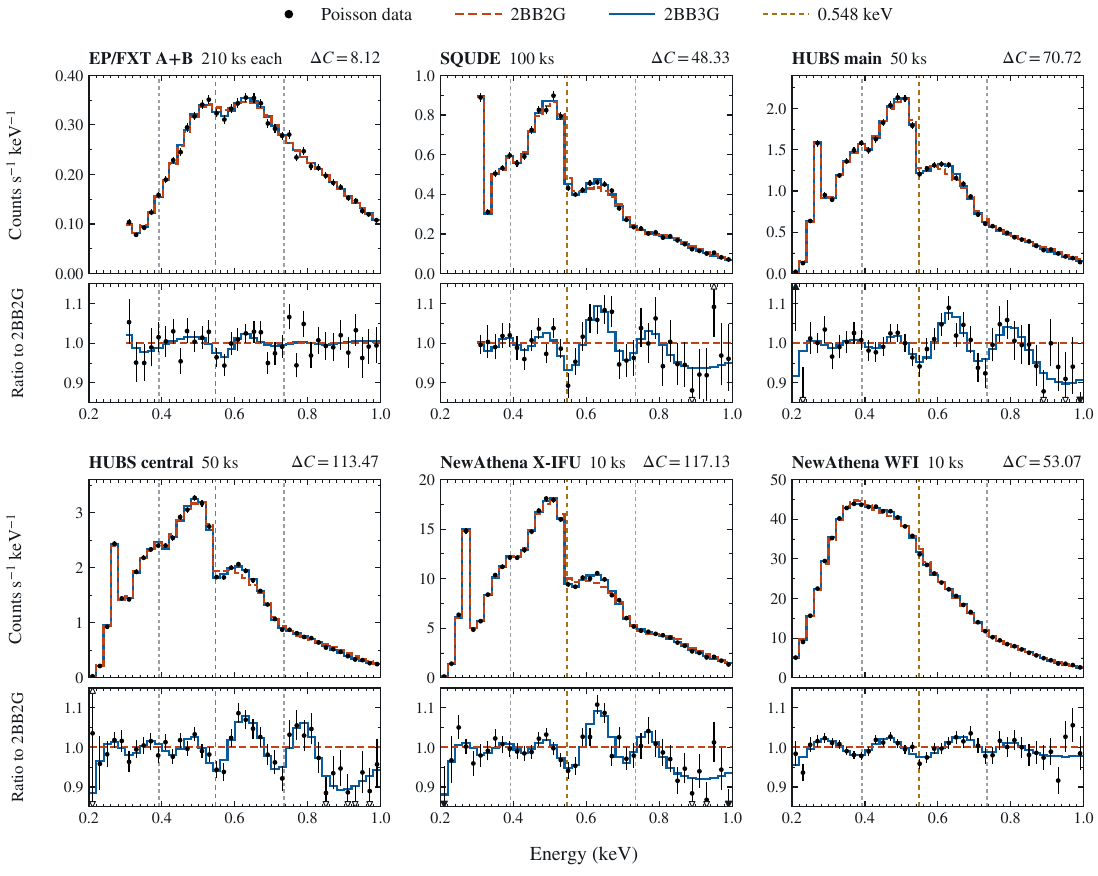}
    \caption{Simulated spectra of J2143 over 0.2--1.0~keV for six instrument configurations.
    The upper panels show the simulated count rates and the best-fitting 2BB2G and 2BB3G models, while the lower panels show their ratios to the best-fitting 2BB2G model.
    Black points represent Poisson realizations with 68.27\% confidence intervals. For each configuration, the realization closest to the median $\Delta C$ is shown.
    Triangles mark data points or error-bar endpoints outside the displayed ratio range.
    The vertical dashed lines mark the input centroid energies of the three absorption features, with the middle feature highlighted in orange.
    The spectra are grouped into approximately 20~eV bins for visualization only, and $\Delta C$ is evaluated over the full fitting energy range.
    }
    \label{fig:j2143-poisson}
\end{figure*}

As shown in Figure~\ref{fig:j2143-poisson}, the differences between the 2BB2G and 2BB3G models near 0.55~keV are more pronounced for SQUDE, HUBS, and NewAthena/X-IFU than for EP/FXT and NewAthena/WFI.
Although SQUDE and WFI yield comparable $\Delta C$ values, SQUDE better resolves the spectral structure associated with the additional absorption feature, despite its larger statistical uncertainties.
Given the limitations of current X-ray observations and EP/FXT, SQUDE is expected to provide the earliest opportunity among the missions considered here to confirm the presence of the 0.55~keV absorption feature.

We next investigate how accurately the parameters of the 0.55~keV feature can be recovered.
Given the limited capability of EP/FXT, we focus on the other five instrument configurations.
For a direct comparison, we adopt a common exposure of 210~ks, comparable to the total exposure of the eROSITA observations used to constrain our input source model.

For each configuration, we fit 100 independent Poisson realizations using MCMC, adopting Gaussian priors on the centroid energies centered on the previously reported values with a standard deviation of 50~eV, truncated to the energy ranges specified above. The results are summarized in Table~\ref{tab:j2143-recovery}.

\begin{table*}[t]
\centering
\caption{Parameter recovery for the 0.55~keV absorption feature with an exposure of 210~ks.}
\label{tab:j2143-recovery}
\begin{minipage}{0.92\textwidth}
\begin{tabular*}{\linewidth}{@{\extracolsep{\fill}}lcccccc@{}}
\hline\hline
 & \multicolumn{2}{c}{$E_2$ (eV)}
 & \multicolumn{2}{c}{$\sigma_2$ (eV)}
 & \multicolumn{2}{c}{$S_2$ (eV)} \\
\cline{2-3}\cline{4-5}\cline{6-7}
Instrument & Recovered & STD & Recovered & STD & Recovered & STD \\
\hline
Input & 547.5 & -- & 49.8 & -- & 56.4 & -- \\
\hline
SQUDE & $549.3_{-9.0}^{+6.8}$ & 10.8 & $50.2_{-7.4}^{+9.4}$ & 9.0 & $58.9_{-19.1}^{+39.6}$ & 40.9 \\
HUBS main & $547.6_{-3.2}^{+3.2}$ & 3.5 & $51.2_{-4.0}^{+4.9}$ & 4.1 & $60.6_{-11.8}^{+18.8}$ & 13.7 \\
HUBS central & $547.5_{-2.5}^{+2.4}$ & 2.5 & $50.3_{-3.1}^{+3.7}$ & 3.5 & $58.7_{-8.6}^{+12.5}$ & 11.5 \\
X-IFU & $547.6_{-1.0}^{+1.0}$ & 0.9 & $49.8_{-1.4}^{+1.5}$ & 1.6 & $56.2_{-3.9}^{+4.5}$ & 4.8 \\
WFI & $546.9_{-3.0}^{+3.6}$ & 2.9 & $48.0_{-5.3}^{+5.4}$ & 4.4 & $52.1_{-12.1}^{+17.8}$ & 11.9 \\
\hline
\end{tabular*}
\par\smallskip
\noindent\hangindent=0.7em
\textit{Note.} The recovered values are the medians of the posterior medians across converged realizations, with the median lower and upper uncertainties of the 68\% credible intervals. STD denotes the corresponding standard deviation across the converged realizations.
\end{minipage}
\end{table*}

The parameter recovery is less reliable for SQUDE and NewAthena/WFI, for which only 90 and 85 out of 100 realizations satisfy the convergence criteria (e.g. $\hat{R}<1.01$).
Both HUBS arrays and NewAthena/X-IFU achieve full convergence, and provide typical measurement uncertainties in $E_2$ smaller than those reported by \citet{ManciniPires2023eROSITA}.
X-IFU provides the tightest constraints, while both HUBS arrays also provide satisfactory constraints.

Taken together, these results suggest that SQUDE could establish the presence of the 0.55~keV absorption feature, while HUBS and NewAthena/X-IFU could characterize its spectral properties and thereby provide more stringent tests of our physical interpretation.
In particular, precise measurements of the line width could help clarify the underlying broadening mechanism.

\section{Conclusions and discussions}
\label{sect:con}
\citet{Pavlov2026J2143} discovered that while the UV emission of J2143 is consistent with an RJ tail, a distinct power-law component dominates its optical and infrared emission.
Motivated by this finding, we propose a model to account for both this power-law component and the observed spin-down of J2143.

In our model, a remnant debris disk feeds a self-similar inflow that transports mass to the magnetospheric boundary.
In the propeller regime ($r_{\rm m}>r_{\rm co}$), the ejected matter carries away stellar angular momentum, while a fraction of the dissipated rotational power accelerates the synchrotron-emitting electrons.
The predicted infrared spectrum could be directly tested with JWST observations.

A key requirement of our model is a weak dipole magnetic field.
The largest $B_{\rm dip,*}$ satisfying all constraints in our parameter scans is $3.72\times10^{12}\,\mathrm{G}$, well below the conventional spin-down estimate of $\sim2\times10^{13}\,\mathrm{G}$.
Independently, interpreting the X-ray absorption features as hydrocyclotron oscillations of the surface electron sea of a bare strangeon star~\citep{Xu2012Hydrocyclotron} yields $B_{\rm s}\simeq1.9\times10^{12}\,\mathrm{G}$, consistent with this requirement.

An important test of the electron sea interpretation is the confirmation of the candidate absorption feature near 0.55~keV.
Among the missions considered, SQUDE is expected to provide the earliest opportunity to confirm its presence, while HUBS and NewAthena/X-IFU could provide more precise measurements of its spectral parameters and more stringent tests of our model.

If the electron sea interpretation is valid, the inferred weak magnetic field would imply that magnetic dipole braking cannot account for the observed spin-down of J2143.
This would support our model, in which the propeller interaction accounts for both the stellar spin-down and the power-law synchrotron emission.

Our propeller scenario is compatible with the presence of an electron sea on the surface of a bare strangeon star.
Although most of the inflowing matter is expelled in the propeller regime, a small fraction may reach the stellar surface and heat the polar caps \citep{YuXu2011Thermal}.
For our reference configuration, accretion of only $\sim8\%$ of the inflowing matter could power the X-ray emission ($L_{*}\sim6\times10^{31}\,\mathrm{erg\,s^{-1}}$).
This leaves ample material to supply the synchrotron-emitting electrons, which require only $\sim0.018\%$ of the inflowing mass.
Around the bare surface, owing to the strangeness barrier, the accreted matter can form a plasma atmosphere extending beyond the polar cap \citep{WangWY_2017}.
The atmosphere can be optically thick in the UV and optical bands, potentially accounting for the cooler thermal component.
In the soft X-ray band, it can remain optically thin, allowing absorption features from the underlying electron sea to be observed.
The combination of accretion heating and synchrotron emission distinguishes our scenario from the fallback disk model of \citet{ref_PAV014}.

\begin{table}[t]
\centering
\caption{Predicted HST/WFC3 flux densities for the M7 and observed values for J2143.}
\label{tab:m7_ir}
\small
\setlength{\tabcolsep}{2pt}
\renewcommand{\arraystretch}{1.3}
\begin{tabular*}{\linewidth}{@{\extracolsep{\fill}}lccc@{}}
\toprule
Source & $N$ & F110W (nJy) & F160W (nJy) \\
\midrule
RX~J0420.0$-$5022 & 2 & $4.5^{+6.6}_{-0.4}$    & $2.4^{+8.5}_{-0.2}$ \\
RX~J0720.4$-$3125 & 4 & $83.4^{+17.5}_{-16.3}$ & $100.6^{+22.5}_{-21.1}$ \\
RX~J0806.4$-$4123 & 2 & $17.5^{+9.9}_{-8.3}$   & $20.8^{+12.7}_{-10.8}$ \\
RX~J1308.6$+$2127 & 3 & $12.3^{+4.1}_{-3.8}$   & $14.4^{+5.3}_{-5.0}$ \\
RX~J1605.3$+$3249 & 5 & $70.8^{+5.6}_{-5.6}$   & $86.4^{+7.4}_{-7.3}$ \\
RX~J1856.5$-$3754 & 4 & $58.9^{+14.9}_{-8.5}$  & $38.4^{+20.7}_{-11.2}$ \\
RX~J2143.0$+$0654 & 2 & $158.4^{+9.3}_{-9.0}$ & $201.8^{+12.0}_{-11.6}$ \\
\midrule
J2143 (observed) & \ldots & $93\pm20$ & $177\pm35$ \\
\bottomrule
\end{tabular*}
\par\smallskip
\begin{minipage}{\linewidth}
\footnotesize\raggedright
\textit{Note.} 
We adopt the HST photometry and $A_V$ values used by \citet{Kaplan2011OpticalUV}.
For each source, we fit $f_\nu^{\rm int}=A_{\rm RJ}\nu^2+A_{\rm PL}\nu^{-0.8}$ to $N$ UV and optical measurements, with $A_{\rm RJ},A_{\rm PL}\geq0$.
The predicted band-averaged point-source flux densities account for extinction (CCM89, $R_V=3.1$).
The uncertainties on the predictions denote $\Delta\chi^2=1$ profile intervals and reflect photometric errors alone.
The observed flux densities of J2143 are from \citet{Pavlov2026J2143}.
\end{minipage}
\end{table}

We also consider whether our model can make predictions for the other members of the M7.
If magnetic reconnection occurs at comparable ion magnetizations $\sigma_{\rm i}$ across the M7, we expect similar synchrotron spectral indices in the slow-cooling regime.
With a common spectral index of $\alpha_{\rm opt}=-0.8$, our fits to the UV-O photometry yield the largest optical synchrotron fraction for J2143, consistent with its having the flattest UV-O spectrum and the largest optical excess among the M7 \citep{Kaplan2011OpticalUV}.
Extrapolating the fitted RJ and power-law components into the infrared, we predict an increase in $f_\nu$ from F110W to F160W for four other members (Table~\ref{tab:m7_ir}).
Among the other six M7 members, J0720 and J1605 are predicted to be the brightest in both filters.
These predictions remain uncertain, as the same extrapolation for J2143 reproduces the F160W measurement but overestimates the F110W flux density by $\sim70\%$.
The extended infrared emission detected around RX~J0806.4$-$4123 \citep{Posselt2018ExtendedIR} and tentatively identified around J2143 \citep{Pavlov2026J2143} may share a common origin, although its interpretation lies beyond the scope of our present model.
If propeller braking is common among the M7, their dipole fields could be substantially weaker than inferred from timing alone, challenging one of the observational arguments for their interpretation as evolved magnetars \citep{vig13,ManciniPires2023eROSITA}.

Last but not least, this research relates to one of the most fundamental problems: the equation of state for supra-nuclear matter in compact objects.
The solution lies in the low-energy regime of the strong interaction~\citep[e.g.,][]{Xu2024}, as set out in one of the Millennium Prize Problems.\footnote{\url{https://www.claymath.org/millennium/yang-mills-the-maths-gap/}}
We should then keep an open mind when seeking answers, and strangeness certainly matters here~\citep{Xia2025}.

\begin{acknowledgements}
We greatly thank Dr. Weiyang Wang and Mr. Shunshun Cao for their inspiring and insightful discussions. This work was supported by the National SKA Program of China
(2020SKA0120100).

We used archival data from the Five-hundred-meter Aperture Spherical radio Telescope (FAST), a Chinese national mega-science facility operated by the National Astronomical Observatories of the Chinese Academy of Sciences (NAOC).
We thank the HUBS collaboration for providing the instrument response files used in our simulations.
We used OpenAI Codex to assist with code development, figure preparation, and manuscript editing.
The authors take full responsibility for the content of this work.
\end{acknowledgements}

\appendix                  %
\section{The reference residence time}
\label{app:residence_time}
Motivated by the simulations of \citet{GiacaloneJokipii1999}, we use the cross-field diffusion timescale to estimate the electron residence time $t_{\rm res}$ relevant to synchrotron cooling.
Near the magnetospheric boundary, velocity shear and magnetic reconnection may generate strong magnetic turbulence.
If electrons are magnetically confined against rapid advection and escape along field lines, their residence time may be governed by cross-field diffusion.

For an order-of-magnitude estimate, we assume Bohm diffusion \citep{Bell2019Bohm}, with
\begin{equation}
    D_\perp\simeq\frac{r_{\rm L}c}{3},
    \qquad
    r_{\rm L}=\frac{\gamma m_ec^2}{eB_{\rm em}}.
\end{equation}
For $B_{\rm em}=100\,\mathrm{G}$ and a pitch angle of $90^\circ$, electrons with a characteristic synchrotron frequency of $10^{15}\,\mathrm{Hz}$ have $\gamma\simeq1.54\times10^3$, yielding $D_\perp\simeq2.6\times10^{14}\,\mathrm{cm^2\,s^{-1}}$.

For a dipole-like magnetic field, a $20\%$ decrease in strength corresponds to a radial distance of
\begin{equation}
    \Delta r=r_{\rm m}(0.8^{-1/3}-1)
    \simeq8.5\times10^7\,\mathrm{cm}.
\end{equation}
Taking this as an illustrative diffusion length, we obtain
\begin{equation}
    t_{\rm diff}\simeq\frac{(\Delta r)^2}{2D_\perp}
    \simeq14\,\mathrm{s}.
\end{equation}

Using $t_{\rm diff}$ as a baseline, we vary $t_{\rm res}$ from $10$ to $20\rm~s$ to examine the sensitivity of the broadband spectrum.
As $t_{\rm res}$ increases, $\alpha_{\rm opt}$ decreases from $-0.704$ to $-0.779$ owing to enhanced synchrotron cooling, remaining well within the observed uncertainty ($\alpha_{\rm opt}=-0.74\pm0.15$).
We adopt the intermediate value of $t_{\rm res}=15\,\mathrm{s}$ for the reference configuration, yielding $\alpha_{\rm opt}\simeq-0.742$.

\section{Dipole-field scaling in the propeller-dominated limit}
\label{app:dipole_scaling}
We derive the scaling relation between $B_{\rm em}$ and $B_{\rm dip,*}$ in the propeller-dominated limit ($f_{\rm m}\simeq1$), holding the stellar parameters, $\zeta$, $\alpha_{\rm vis}$, and $\Gamma_{\rm eff}$ fixed.

Consider the equatorial dipole field $B_{\rm dip}(r)=\mu_{\rm dip}/r^3$. 
At the magnetospheric boundary, $B_{\rm em}=\zeta B_{\rm dip}(r_{\rm m})$, so the surface dipole field is
\begin{equation}
    B_{\rm dip,*}
    = \frac{B_{\rm em}}{\zeta}
      \left(\frac{r_{\rm m}}{R_*}\right)^3
    \propto B_{\rm em} r_{\rm m}^3.
\end{equation}

To eliminate $r_{\rm m}$ from this relation, we need to express it in terms of $B_{\rm em}$.
For the self-similar inflow, $H\propto r$, $u\propto r^{-1/2}$, and $c_s^2\propto r^{-1}$ \citep{NarayanYi1994}.
Combining mass conservation with Equations~\ref{eq:torque} and~\ref{eq:boundary} gives
\begin{align}
    \dot M &\simeq \frac{N_*}{\Omega_*r_{\rm m}^2}
    \propto r_{\rm m}^{-2},\nonumber\\
    \rho_{\rm m}&=\frac{\dot M}{4\pi r_{\rm m}H_{\rm m}u_{\rm m}}
    \propto r_{\rm m}^{-7/2},\nonumber\\
    \frac{B_{\rm dip}^2(r_{\rm m})}{8\pi}
    &=\rho_{\rm m}(c_{s,\rm m}^2+u_{\rm m}^2)
    \propto r_{\rm m}^{-9/2}.
\end{align}

It follows that $r_{\rm m}\propto B_{\rm em}^{-4/9}$, and substituting this scaling into the dipole mapping yields
\begin{equation}
    B_{\rm dip,*}\propto B_{\rm em} r_{\rm m}^3
    \propto B_{\rm em}^{-1/3}.
    \label{eq:dipole_scaling}
\end{equation}

\bibliographystyle{aasjournalv7.1}
\bibliography{reference}

\label{lastpage}

\end{document}